\documentclass[final, namedreferences,optionalrh,solaromanenum]{spr-sola}
\usepackage{graphicx}                    
\usepackage{subfig}
\usepackage{amssymb}        
\usepackage{color}                       
\usepackage{pdflscape}
\usepackage{longtable}
\usepackage{booktabs}
\usepackage{url}
\usepackage{amsmath}
\usepackage{lineno}

\usepackage[dvipsnames]{xcolor}

\usepackage[
    colorlinks=true,
    linkcolor=blue,
    citecolor=blue,
    urlcolor=blue,
    pdfauthor={Dr. K. Sasikumar Raja}, 
    pdfsubject={Solar Observations},
]{hyperref}

\usepackage{rotating} 
\usepackage{array}
\usepackage{longtable}
\usepackage{supertabular}
\usepackage{booktabs}  

\chardef\us=`\_
\begin{document}

\linenumbers

\begin{frontmatter}

\title{Estimation of coronal magnetic fields using type III/II solar radio bursts associated with same active region}

%
\author[addressref={aff1,aff2},corref,email={aditi.sharma@iiap.res.in}]{\inits{Aditi }\fnm{ Aditi }\snm{Sharma}\orcid{0009-0006-5550-0557}}

\author[addressref={aff1,aff2},email={sasikumar.raja@iiap.res.in}]{\inits{K. }\fnm{K. }\snm{Sasikumar Raja}\orcid{0000-0002-1192-1804}}

\author[addressref={aff1},email={ramesh@iiap.res.in}]{\inits{R. }\fnm{R. }\snm{Ramesh}\orcid{0000-0003-2651-0204}}

\author[addressref={aff1},email={kathir@iiap.res.in}]{\inits{C. }\fnm{C. }\snm{Kathiravan}\orcid{0000-0002-6126-8962}}

\author[addressref={aff3},email={cmonstein@swissonline.ch}]{\inits{C. }\fnm{Christian }\snm{Monstein}\orcid{0000-0002-3178-363X}}

%
\runningauthor{Aditi et al}
\runningtitle{Solar radio bursts and coronal magnetic fields}

\address[id=aff1]{Indian Institute of Astrophysics, Koramangala-560 034, Bengaluru, India}

\address[id=aff2]{Pondicherry University, R.V. Nagar, Kalapet 605014, Puducherry, India}

\address[id=aff3]{Istituto ricerche solari Aldo e Cele Dacco` (IRSOL), Universita` della Svizzera italiana, Locarno, Switzerland}

\begin{abstract}

Meter-wave solar radio bursts provide important diagnostics of the coronal plasma and magnetic fields. For instance, the band splitting of the fundamental and harmonic emissions of type II bursts is often used to estimate coronal magnetic fields. Similarly, groups of quasi-periodic type III bursts originating from the same active region can be also used to estimate coronal magnetic fields. On 2026 March 18, a group of type III bursts followed immediately by a split-band type II burst were observed. We find that the magnetic fields derived using the above two independent techniques in the present case are consistent with each other. The results show that the magnetic field ($B$) decreases from 
${\approx}1.12~\mathrm{G}$ to $0.29~\mathrm{G}$ in the heliocentric distance ($r$) range of
$\sim 1.4$ to $2.3~R_{\odot}$. The radial variation follows a power-law dependence of the form $B(r) = 3.13r^{-2.91}$.

\end{abstract}
%

\end{frontmatter}

%

\section{Introduction}\label{sec:intro}

The solar corona is the source of a wide range of dynamic phenomena associated with coronal mass ejections (CMEs) and solar flares. These transients 
are primarily driven by complex magnetic fields \citep{1947Natur.160..256P, 2005A&A...441..319M,Gopalswamy2006}. It is known that coronal magnetic field plays a crucial role in governing the structure, and evolution of these phenomena, as well as in controlling the acceleration and propagation of charged particles in the solar atmosphere.
Therefore, estimating the magnetic field strength in the corona is essential for understanding the underlying physical processes responsible for solar activity.
However, direct measurements of the coronal magnetic field remain challenging due to the optically thin nature of the corona and the limitations of traditional techniques such as the Zeeman and Hanle effect, which are difficult to apply at coronal heights \citep{KSR2022, Vema2013, Lin2004}. 
The solar flares and CMEs are often associated with the generation of various types of solar radio bursts. 

The bursts are broadly classified into five types based on their morphology and drift rates in the dynamic spectrum which
presents intensity as a function of time and frequency \citep{Wild1950}. The most frequent among them are  type II \& III bursts. Type II radio bursts are characterized by their slow frequency drift, typically around $0.1~\mathrm{MHz\,s^{-1}}$, and are associated with shock waves propagating through the solar corona \citep{ Nelson1985srph.book..333N, Gopalswamy2006,Aurass1997,2003A&A...400..329M, Ramesh12, Ramesh2022, Jha2025}. In contrast, Type III radio bursts exhibit fast frequency drift (${\approx}80~\mathrm{MHz\,s^{-1}}$ at 100 MHz and ${\approx}0.1~\mathrm{MHz\,s^{-1}}$ at 10 MHz, \citealp{Alvarez1973})
and are generated by beams of energetic electrons traveling along open magnetic field lines \citep{1985srph.book..289S}.

In dynamic spectra, type II radio bursts typically appear as two distinct emission bands corresponding to the fundamental and harmonic components \citep{1954AuJPh...7..439W}. These bands often exhibit further splitting into upper and lower frequency branches.
Type II bursts are observed over a wide range of wavelengths, from meter to decameter–hectometer and kilometer wavelengths (see, e.g. \citealp{2004P&SS...52.1399G}). Those detected beyond approximately $3~R_{\odot}$ are generally referred to as interplanetary Type II bursts.

Since the plasma frequency ($f_{p}$) is proportional to the square root of the electron density ($n_{e}$), the observed emission frequency provides a direct diagnostic of the coronal plasma density. The band splitting in type II radio bursts is interpreted as emission originating from the upstream and downstream regions of a propagating shock front \citep{1975ApL....16...23S,2001A&A...377..321V,Hari2014}.
This split-band feature in the type II bursts serves as a powerful diagnostic tool, allowing the estimation of key physical parameters such as the shock speed, Alfv\'en speed, and coronal magnetic field as a function of heliocentric distance \citep{1974IAUS...57..389S,2002A&A...396..673V,2007ApJ...665..799C,Zimovets2012,Mancuso2013,Hari2015,Kishore2016,Alissandrakis2021,2022ApJ...940...80R,Normo2025}.
In addition to the type II bursts, there is a group of type III bursts that shows quasi-periodicity 
can be also used to estimate the coronal magnetic fields (see, e.g. \citealp{Ramesh2003,2013ApJ...775...38S}). The quasi-periodicity is considered to be related to the electron injection/acceleration process \citep{1984ApJ...279..857R,Mangeney1989,Roelof1989,Raoult1990,Aschwanden1994,2001ApJ...562L.103A,Kupriyanova2016,Ramesh2020}. In the present study, we used e-CALLISTO observations of a group of quasi-periodic type III bursts which were immediately followed by a split-band type II burst from the same active region to estimate the associated coronal magnetic fields. We further show that the magnetic fields measured using two independent methods are consistent.

\section{Observations}\label{sec:observation}

\begin{figure}[t!]
    \centering
    \includegraphics[scale=0.8]{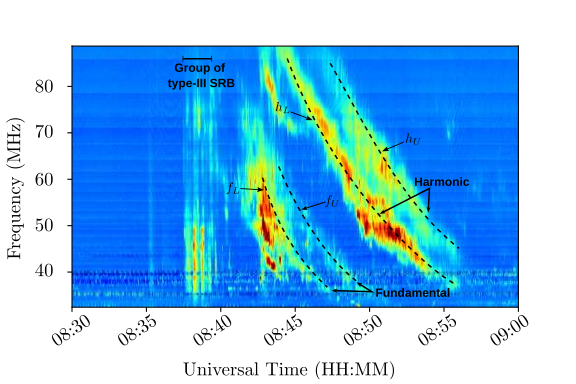}
    \caption{Dynamic spectrum of the solar radio event observed on 2026 March 18 in the frequency range 89--32 MHz using the CALLISTO Gauribidanur station, India. The spectrum shows both type III group and type II solar radio bursts (SRB). Type II burst exhibits  band-splitting in both fundamental and harmonic emission.}
    \label{fig:spectrum}
\end{figure}

\begin{figure}[t!]
    \centering
    \includegraphics[scale=0.4]{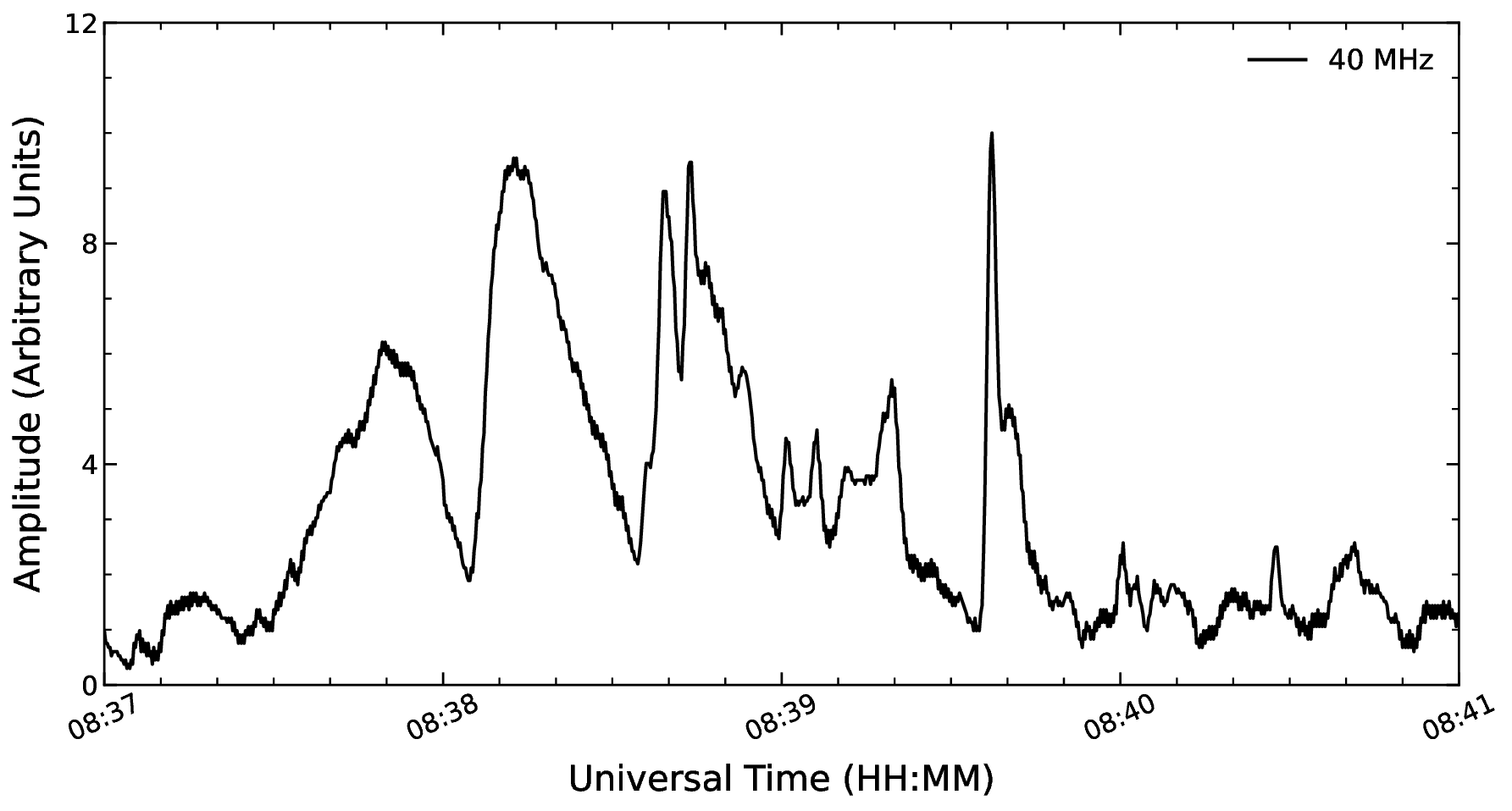}
    \caption{Light curve of the type III burst in Figure \ref{fig:spectrum} at 40 MHz during 08:37\,-\,08:41 UT.}
    \label{fig:Mean light curve}
\end{figure}

The radio spectral observations analyzed in this study were obtained with the INDIA-GAURI station of the e-CALLISTO network 
\citep{Benz2009}\footnote{\url{https://www.e-callisto.org/}}. The observations cover the frequency range 32\,-\,89~MHz. The temporal and spectral resolutions are 250\,msec and 312.5\,kHz, respectively.
The station is in the Gauribidanur radio observatory \citep{Monstein2007,2011ASInC...2...55R},
located approximately 80 km north of Bangalore, India. The  geographic coordinates are $77^\circ 27'07''$ E longitude and $13^\circ 36'12''$ N latitude.
Figure~\ref{fig:spectrum} shows the dynamic spectrum of the radio observations between 08:30 and 09:00 UT on 2026 March 18.
The bright and nearly vertical intense emission features, closely spaced in time  
during ${\approx}$08:37\,-\,08:40\,UT, belong to the category of a type III burst group. It is well known that fast drift towards lower frequencies with time is the characteristic of type III bursts in spectral observations (Section 1). We assume the emission to be harmonic since observations with the wide band Gauribidanur 
LOw-frequency Solar Spectrograph (GLOSS; \citealp{Kishore2014}) indicate that the same type III burst group is seen at higher frequencies (${\gtrsim}$\,200\,MHz) also\footnote{\url{https://www.iiap.res.in/centers/gro/grids}}. It is known that fundamental emission is inhibited in type III bursts which extend to such high frequencies \citep{1985srph.book..289S}.
Figure~\ref{fig:Mean light curve} shows the time profile of the type III bursts corresponding to 40 MHz. The bursts are clearly quasi-periodic. 
Fast drifting type III bursts are followed by slowly drifting bands of intense  emission during ${\approx}$08:40\,-\,08:55\,UT. The emission consists of two distinct bands corresponding to the fundamental (F) and harmonic (H) components. The slow drift and the presence of F \& H components are the typical spectral characteristics of type II radio bursts (Section 1). 
The H component is observed at approximately twice the frequency of the F component.
Both the F \& H components exhibit band splitting into upper (U) and lower (L) frequency branch. $f_{L}$, $f_{U}$, $h_{L}$, \& $h_{U}$ are the fundamental and harmonic emission from the lower and upper bands, respectively (Figure~\ref{fig:spectrum}). The bursts are closely associated with a 1N class 
H${\alpha}$ flare from the sunspot active region AR14392
\footnote{\url{https://www.solarmonitor.org/data/2026/03/18/meta/noaa_events_raw_20260318.txt}}, located at heliographic coordinates S14W05. The onset of the flare is at ${\approx}$08:32\,UT, with peak at ${\approx}$08:39\,UT. The Geostationary Operational Environmental Satellite 19 (GOES 19) reported a M2.7 class soft X-ray flare around the same time. The onset is at ${\approx}$08:26\,UT, with peak at ${\approx}$08:42\,UT. The Large Angle and Spectrometric Coronagraph C2 (LASCO-C2, \citealp{Brueckner1995}) onboard Solar and Heliospheric Observatory (SoHO) observed a 
CME at ${\approx}$09:24\,UT when its leading edge was at near ${\approx}2.34R_{\odot}$. The central position angle and angular width of the CME are ${\approx}$278$^{\circ}$ and ${\approx}$130$^{\circ}$, respectively\footnote{\url{https://cdaw.gsfc.nasa.gov/CME_list/UNIVERSAL_ver2/2026_03/yht/20260318.092420.w130p.v0384.p271g.yht}}.
The linear speed and acceleration of the CME in the plane-of-sky are
$384~\mathrm{km\,s^{-1}}$ and ${\approx}$-1.4\,$\rm m\,s^{-2}$, respectively.

The extrapolated onset time of the CME, based on quadratic fit to its height-time measurements in the SoHO/LASCO field-of-view is ${\approx}$08:43\,UT. This is close to the occurrence time of the maximum in the flares mentioned above. 
So, the CME is mostly associated with the same active region AR14392 as the flares. 
Since the region is located near the center of the solar disk, the CME propagation is expected to be primarily along the Sun-Earth line. Hence, the linear speed of the CME  reported in the catalog is predominantly the expansion speed of the CME ($V_{exp}$).
The half-angular width ($w$) of the CME
is $65^{\circ}$. So, the radial speed of the CME can be calculated as,
$
V_{\mathrm{rad}}
=
\frac{1}{2}\left[1+\cot w\right]V_{\mathrm{exp}}$ \citep{Gopalswamy2012}.
\noindent Substituting $V_{\mathrm{exp}}$\,=\,$384~\mathrm{km\,s^{-1}}$ and $w$\,=\,$65^{\circ}$ gives $V_{\mathrm{rad}}{\approx}282~\mathrm{km\,s^{-1}}$.

\section{Results and Discussions}\label{sec:results}

\subsection{Magnetic field estimation using split-band type II radio bursts}

The relative separation between these upper and lower bands in a split-band type II burst  provides a diagnostic of the shock compression and hence the coronal magnetic 
field \citep{1974IAUS...57..389S,2004A&A...413..753V}. The relative bandwidth (BDW) in the case of a split-band type II burst is,
\begin{equation}
\mathrm{BDW} = \frac{f_u - f_l}{f_l}
\end{equation}
where $f_u$ and $f_l$ are the frequencies in the upper and lower bands of the split-band, respectively. In the present case, we have used the $h_u$ and $h_l$ bands in Figure \ref{fig:spectrum} for the analysis since they are seen with better contrast in nearly the entire frequency range of 89\,MHz to 32\,MHz. 
Most of the data points are derived from $h_u$ and $h_l$ bands by using an observationally derived harmonic-to-fundamental 
frequency ratio of $\approx 2$. In addition, we have also used the $f_u$ and $f_l$ bands, wherever possible, to increase the number of data points for analysis. 
Table 1, columns 1\,-\,3 shows the estimated values of BDW along with the corresponding frequencies for the type II burst in Figure \ref{fig:spectrum}. 
Since the plasma frequency is proportional to the square root of the electron density, the ratio of the split-band frequencies provides a direct estimate of the density compression across the shock. The density compression ratio $X$ is given by:
\begin{equation}
X = \frac{n_2}{n_1} = \left( \frac{f_u}{f_l} \right)^2 = (1 + \mathrm{BDW})^2
\end{equation}
where $n_2$ and $n_1$ represent the downstream and upstream electron densities, respectively. The values of $X$ in the present case are listed in the 4th column in Table 1.
Assuming a quasi-perpendicular shock \citep{Jebaraj2021,Kouloumvakos2021}, the Alfv\'en Mach number ($M_A$) can be derived from the density compression ratio using the MHD shock jump conditions as,
\begin{equation}
M_A = \sqrt{\frac{X (X + 5)}{2(4 - X)}}
\end{equation}

\noindent Equation~(3) results from the Rankine--Hugoniot conditions for a MHD shock (see, e.g. \citealp{2002A&A...396..673V}). The applicability of this relation assumes a quasi-perpendicular shock geometry, negligible upstream thermal pressure (${\beta}{\ll}1$), and an adiabatic index of ${\gamma}{=}5/3$. The $M_A$ values for the Type~II burst in the present case are shown in column~5 of Table~\ref{tab:typeII}.

The plasma frequency ($f_{p}$) is related to the local electron density ($n_{e}$) as, $f_{p}$\,=\,8980${\sqrt{n_{e}}}$, where $f_{p}$ and $n_{e}$ are in units of Hz and cm$^{-3}$, respectively. To estimate the heliocentric distance ($r$), we used \cite{1961ApJ...133..983N} coronal electron density model, i.e.,
$n_{e}(r)$\,=\,$4.2{\times}10^{4}{\times}10^{4.32/r}$.
By combining the plasma frequency relation with the above density model, the heliocentric distance corresponding to a given emission frequency can be determined.
The coronal magnetic field strength can be estimated using the relation, 
$B$\,=\,$5.1{\times}10^{-5}\,V_A\,f_l$,
where the Alfv{\'e}n speed $V_A$ is in units of km\,s$^{-1}$.

It is known that 
$V_A$\,=\,$\frac{V_s}{M_A}$, where $V_s$ is the shock speed, and $M_A$ is the Alfv\'en Mach number.

We estimated the shock speed using the relation (see, e.g. \citealp{2009SoPh..259..227G,Vema2022}),
\begin{equation}
V_s = -\frac{2R}{\alpha f_{avg}} \frac{df}{dt}
\end{equation}

\noindent where $R$ is the heliocentric distance corresponding to the start frequency in the lower-frequency branch of the harmonic component ($h_l$) of the split-band type II burst. The start frequency of $h_l$ in Figure \ref{fig:spectrum} is 
${\approx}81.8~\mathrm{MHz}$. The corresponding heliocentric distance is 
$R{\approx}1.31\,R_{\odot}$. $f_{avg}$ is the average frequency of the type II burst,
$df/dt$ is the observed frequency drift rate, and ${\alpha}$ is the density gradient.

The values of the above parameters, estimated using the observations in Figure \ref{fig:spectrum} are:
$df/dt\,{\approx}\,0.086\,\rm MHz\,s^{-1}$, 
$f_{avg}\,{\approx}$\,58.7\,MHz, and ${\alpha}{\approx}-5.6$. We used
\citet{1961ApJ...133..983N} model mentioned earlier, for calculating ${\alpha}$. Substituting the above values in Equation~(4), we obtain $V_s\approx474~\mathrm{km\,s^{-1}}$ which is larger than $V_{exp}$ and $V_{rad}$ \citep[see e.g.][]{Gop2012}. 

The values of $v_{A}$ and $B$ at different $r$ for the type II burst in Figure \ref{fig:spectrum} are listed in columns 6\,-\,8 in Table 1. The variation in the estimated values of $B$ with $r$ is shown in Figure~\ref{fig:ErrorBar} (red colour data points). 

\subsection{Magnetic field estimation using quasi-periodic type III radio bursts}

Type III radio bursts which occur in groups often show quasi-periodicity which can be used to estimate the Alfv\'en speed in the corona (see, e.g. \citealp{Ramesh2005}).

Following \citet{1984ApJ...279..857R}, \citet{Ramesh2005}, and \citet{2013ApJ...775...38S}, the Alfv\'en speed can be estimated from the observed quasi-periodicity using the relation,
\begin{equation}
V_A=\frac{2.6a}{p},
\label{eq:alfven_typeIII}
\end{equation}
\noindent where $p$ is the observed periodicity and $a$ represents the characteristic 
size of the electron acceleration/injection region. We adopted $a{\approx}3500~\mathrm{km}$, consistent with the value used in previous studies \citep{Aschwanden1994,Ramesh2005,2013ApJ...775...38S}.

We further investigated whether the observed Type III bursts are due to fundamental or harmonic plasma emission. For this purpose, we generated light curves of the type III bursts in Figure \ref{fig:spectrum} at 
typical frequencies like 76\,MHz and 48\,MHz. By comparing the corresponding peaks in the light curves at the above two frequencies,
we find a mean drift rate  

$
\left\langle
\left|\frac{df_{\mathrm{obs}}}{dt}\right|
\right\rangle
\approx 1.74~\mathrm{MHz\,s^{-1}}
$
between the above two frequencies. The expected drift rate between the above two frequencies from statistical studies
is ${\approx}$20.6\,MHz\,$\rm s^{-1}$ \citep{Alvarez1973,Melnik2021}. If we consider 38\,MHz and 24\,MHz, assuming that 76\,MHz and 48\,MHz are harmonics, then the 
expected drift rate is ${\approx}$5.7\,MHz\,$\rm s^{-1}$. This is more closer
to the above mentioned drift rate
of ${\approx}$1.74\,MHz\,$\rm s^{-1}$
calculated from the observations. This suggests that 
the type III bursts present in the frequency range 89\,-\,32\,MHz in Figure \ref{fig:spectrum} correspond most likely to harmonic emission.

Using Fourier analysis we find that periodicities in the type III burst group at different frequencies. Columns 1 \& 2 of Table \ref{tab:typeIII} shows the frequencies and the estimated periodicities, respectively.

Note the frequency of observations (89\,-\,32\,MHz) in Figure \ref{fig:spectrum} are divided by 2 since we had assumed the emission is due to harmonic component (Section 2).
The estimated values of $V_{A}$ are shown in column 3 of Table \ref{tab:typeIII}.

\begin{figure}[t!]
    \centering
    \includegraphics[scale=0.7]{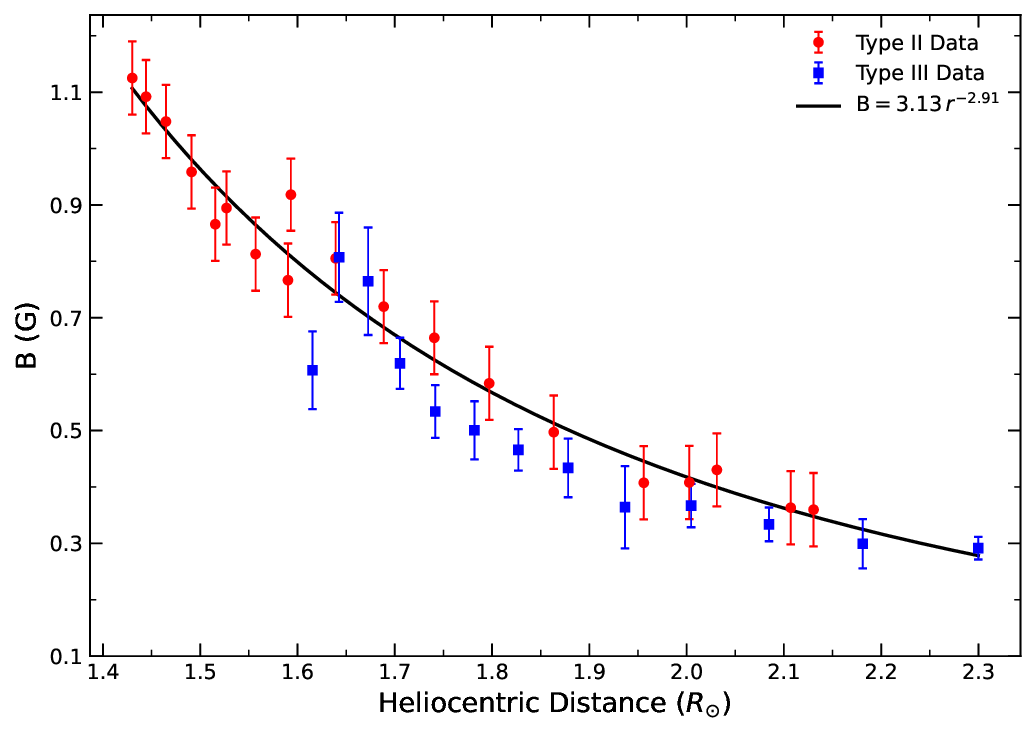}
    \caption{Variation of coronal magnetic field strength ($B$) with heliocentric distance ($r$) for the type II (red color) and type III radio bursts (blue color) in Figure \ref{fig:spectrum}. 
    The combined data points are well described by a power-law relation $B(r)$\,=\,$3.13r^{-2.91}$.
    The magnetic fields derived using type II and type III bursts are consistent.}
    \label{fig:ErrorBar}
\end{figure}

The coronal magnetic field strength ($B$) can be estimated from the Alfv\'en speed using the relation \citep{1978SoPh...57..279D}, 
$V_A$\,=\,2.05${\times}10^{6} \, B \, n_e^{-1/2}$,
where $V_A$ is the Alfv\'en speed in cm\,$\rm s^{-1}$, $B$ in Gauss, and electron density $n_e$ in cm$^{-3}$. Columns 4 \& 5 in Table \ref{tab:typeIII} show the heliocentric distances corresponding to the frequencies in column 1, and the estimated values of $B$ for the quasi-periodic type III burst in Figure \ref{fig:spectrum}, 
respectively. The variation in $B$ with $r$ is shown in Figure~\ref{fig:ErrorBar} (blue colour data points).
The values of $B$ at different $r$, and the variation with $r$ are consistent with the corresponding numbers for the type II bursts. The data points are well described by a power-law fit $B(r)$\,=\,$Ar^{\alpha}$, with index 
${\alpha}{\approx}$\,--2.91. The value of $A$ is ${\approx}$3.13 (Figure \ref{fig:ErrorBar}).
We would like to note here that recently \citet{Shevchuk2024} estimated 
$B{\approx}0.4~\mathrm{G}$ at $r{\approx}1.9\,R_{\odot}$
from circular polarization observations of decameter radio spikes. 

According to the the above mentioned power-law relation derived in the present study,
$B(1.9){=}3.13(1.9)^{-2.91}{\approx}0.48~\mathrm{G}$.
There is a good agreement between the estimates of $B$ in the two cases.
Considering that the two studies correspond to different solar events and different 
radio diagnostics, the consistency in the results 
provides additional support for the magnetic field values presented in Figure~\ref{fig:ErrorBar}.

\newpage
\setlength{\tabcolsep}{4pt}        
\renewcommand{\arraystretch}{0.9}  

\begin{small}

\begin{longtable}{cccccccc}
\caption{Parameters corresponding to the split-band type II radio burst.
Numbers (1)\,-\,(8) in the last row indicate the columns in the Table.}
\label{tab:typeII}\\

\hline
\hline
$f_u$ & $f_l$ & BDW & $X$ & $M_A$ & $V_A$ & $r$ & $B$ \\
(MHz) & (MHz) & & & & ($\rm km\,s^{-1}$) & ($R_{\odot}$) & (G) \\
\hline
\endhead

\multicolumn{8}{c}{Derived from Fundamental Band} \\
\hline

69.60 & 59.60 & 0.17 & 1.36 & 1.28 & 370& 1.43 & 1.12\\
67.10 & 57.60 & 0.16 & 1.36 & 1.28 & 372& 1.44 & 1.09\\
63.70 & 54.90 & 0.16 & 1.35 & 1.27 & 374& 1.46 & 1.05\\
61.00 & 51.70 & 0.18 & 1.39 & 1.31 & 364& 1.49 & 0.96\\
59.40 & 49.00 & 0.21 & 1.47 & 1.37 & 346& 1.52 & 0.87\\
56.10 & 47.80 & 0.17 & 1.38 & 1.29 & 367& 1.53 & 0.89\\
53.70 & 44.90 & 0.20 & 1.43 & 1.34 & 355& 1.56 & 0.81\\
50.00 & 42.00 & 0.19 & 1.42 & 1.33 & 358& 1.59 & 0.77\\
\hline
\multicolumn{8}{c}{Derived from Harmonic Band} \\
\hline
44.45 & 41.75 & 0.06 & 1.13 & 1.10 & 431& 1.59 & 0.92\\
41.85 & 38.25 & 0.09 & 1.19 & 1.15 & 413& 1.63 & 0.80\\
38.85 & 35.00 & 0.11 & 1.23 & 1.17 & 403& 1.69 & 0.72\\
35.40 & 32.05 & 0.10 & 1.22 & 1.17 & 407& 1.74 & 0.66\\
33.15 & 29.30 & 0.13 & 1.28 & 1.21 & 391& 1.80 & 0.58\\
31.15 & 26.55 & 0.17 & 1.38 & 1.29 & 367& 1.86 & 0.50\\
28.60 & 23.40 & 0.22 & 1.49 & 1.39 & 341& 1.95 & 0.41\\
26.05 & 22.05 & 0.18 & 1.39 & 1.31 & 363& 2.00 & 0.41\\
23.90 & 21.30 & 0.12 & 1.26 & 1.19 & 396& 2.03 & 0.43\\
22.95 & 19.50 & 0.18 & 1.38 & 1.30 & 365& 2.11 & 0.36\\
22.15 & 19.00 & 0.16 & 1.36 & 1.28 & 371& 2.13 & 0.36\\
\\
(1) & (2) & (3) & (4) & (5) & (6) & (7) & (8) \\
\hline
\hline
\end{longtable}

\end{small}

\setlength{\tabcolsep}{4pt}

\begin{small}

\begin{longtable}{ccccccccc}
\caption{Parameters corresponding to the quasi-periodic type III radio bursts.
 Numbers (1)\,-\,(5) in the last row indicate the columns in the Table.}
\label{tab:typeIII}\\

\hline
$f_p$ & p & $V_A$ & $r$ & $B$ \\
(MHz) & (s) & $\rm (km\,s^{-1})$ &($R_{\odot}$) & (G) \\
\hline
\endfirsthead

40 & 32.58 & 279 & 1.62& 0.60\\
38 & 23.27 & 391 & 1.64& 0.81\\
36 & 23.27 & 391 & 1.67& 0.76\\
34 & 27.14 & 335 & 1.71& 0.62\\
32 & 29.63 & 307 & 1.74& 0.53\\
30 & 29.63 & 307 & 1.78& 0.50\\
28 & 29.72 & 306 & 1.83& 0.46\\
26 & 29.63 & 307 & 1.88& 0.43\\
24 & 32.58 & 279 & 1.94& 0.36\\
22 & 29.63 & 307 & 2.00& 0.37\\
20 & 29.63 & 307 & 2.08& 0.33\\
18 & 29.73 & 306 & 2.18& 0.30\\
16 & 27.14 & 335 & 2.29& 0.29\\

\\
(1) & (2) & (3) & (4) & (5) \\
\hline
\end{longtable}

\end{small}

\section{Summary}

Using e-CALLISTO solar radio observations on 2026 March 18 from the Gauribidanur observatory, we analyzed the dynamic spectra of a group of quasi-periodic type III bursts which were immediately followed by a split-band type II burst from the same active region. The frequency range is 89\,-\,32\,MHz. The coronal magnetic field strength ($B$) was estimated independently using the band-splitting technique for the type II bursts and quasi-periodicity analysis for the type III bursts.

The derived magnetic fields using both the type II and III bursts decreases from about 
${\approx}1.12~\mathrm{G}$ to ${\approx}0.29~\mathrm{G}$ in the heliocentric distance 
$r\,{\approx}$\,1.4\,-\,2.3$R_{\odot}$ range (89\,-\,32\,MHz). The variation is well described by a power-law fit of the form
$B(r)$\,=\,3.13$r^{-2.91}$.

There is a good consistency between the estimates of $B$ from the two different types of bursts, with different diagnostic methods. Furthermore, the results are independent of the assumed coronal electron density model since the same model is used for both the bursts. 

In summary, the present work demonstrates that the combined analysis of type II and type III radio bursts from the same active region similar to those reported in the present case is a reliable tool to estimate the coronal magnetic field.

%


\begin{acks}
We are grateful to the Gauribidanur observatory team for their help in the observations and upkeep of the facilities. Fachhochschule Nordwestschweiz (FHNW),
Institute for Data Science in Brugg/Windisch, Switzerland is acknowledged for hosting the e-Callisto network data.  We thank the reviewer for insightful comments which helped to present the results more clearly.
\end{acks}

%
%
%
%
%
%
%

%
%
\bibliographystyle{spr-mp-sola}
\bibliography{main}  

@ARTICLE{1947Natur.160..256P,
       author = {{Payne-Scott}, Ruby and {Yabsley}, D.~E. and {Bolton}, J.~G.},
        title = "{Relative Times of Arrival of Bursts of Solar Noise on Different Radio Frequencies}",
      journal = {\nat},
         year = 1947,
        month = aug,
       volume = {160},
       number = {4060},
        pages = {256-257},
          doi = {10.1038/160256b0},
       adsurl = {https://ui.adsabs.harvard.edu/abs/1947Natur.160..256P}
}

@ARTICLE{1954AuJPh...7..439W,
       author = {{Wild}, J.~P. and {Murray}, J.~D. and {Rowe}, W.~C.},
        title = "{Harmonics in the Spectra of Solar Radio Disturbances}",
      journal = {Aust. J. Phys.},
         year = 1954,
        month = sep,
       volume = {7},
        pages = {439},
          doi = {10.1071/PH540439},
       adsurl = {https://ui.adsabs.harvard.edu/abs/1954AuJPh...7..439W}
}

@ARTICLE{1961ApJ...133..983N,
       author = {{Newkirk}, Jr., Gordon},
        title = "{The Solar Corona in Active Regions and the Thermal Origin of the Slowly Varying Component of Solar Radio Radiation.}",
      journal = {\apj},
         year = 1961,
        month = may,
       volume = {133},
        pages = {983},
          doi = {10.1086/147104},
       adsurl = {https://ui.adsabs.harvard.edu/abs/1961ApJ...133..983N}
}

@INPROCEEDINGS{1974IAUS...57..389S,
	author = {{Smerd}, S.~F. and {Sheridan}, K.~V. and {Stewart}, R.~T.},
	title = "{On Split-Band Structure in Type II Radio Bursts from the Sun (presented by S.F. Smerd)}",
	booktitle = {Coronal Disturbances},
	year = 1974,
	editor = {{Newkirk}, Gordon Allen},
	series = {IAU Symposium},
	volume = {57},
	month = jan,
	pages = {389},
	adsurl = {https://ui.adsabs.harvard.edu/abs/1974IAUS...57..389S}
}

@ARTICLE{1975ApL....16...23S,
	author = {{Smerd}, S.~F. and {Sheridan}, K.~V. and {Stewart}, R.~T.},
	title = "{Split-Band Structure in Type II Radio Bursts from the Sun}",
	journal = {\aplett},
	year = 1975,
	month = feb,
	volume = {16},
	pages = {23},
	adsurl = {https://ui.adsabs.harvard.edu/abs/1975ApL....16...23S}
}

@ARTICLE{1978SoPh...57..279D,
       author = {{Dulk}, G.~A. and {McLean}, D.~J.},
        title = "{Coronal magnetic fields.}",
      journal = {\solphys},
         year = 1978,
        month = apr,
       volume = {57},
       number = {2},
        pages = {279-295},
          doi = {10.1007/BF00160102},
       adsurl = {https://ui.adsabs.harvard.edu/abs/1978SoPh...57..279D}
}

@ARTICLE{1984ApJ...279..857R,
       author = {{Roberts}, B. and {Edwin}, P.~M. and {Benz}, A.~O.},
        title = "{On coronal oscillations}",
      journal = {\apj},
         year = 1984,
        month = apr,
       volume = {279},
        pages = {857-865},
          doi = {10.1086/161956},
       adsurl = {https://ui.adsabs.harvard.edu/abs/1984ApJ...279..857R}
}

@INCOLLECTION{1985srph.book..289S,
       author = {{Suzuki}, S. and {Dulk}, G.~A.},
        title = "{Bursts of type III and type V.}",
    booktitle = {Solar Radiophysics: Studies of Emission from the Sun at Metre Wavelengths},
         year = 1985,
       editor = {{McLean}, D.~J. and {Labrum}, N.~R.},
    publisher = {Cambridge University Press},
        pages = {289-332},
       adsurl = {https://ui.adsabs.harvard.edu/abs/1985srph.book..289S}
}

@ARTICLE{2001A&A...377..321V,
       author = {{Vr{\v{s}}nak}, B. and {Aurass}, H. and {Magdaleni{\'c}}, J. and {Gopalswamy}, N.},
        title = "{Band-splitting of coronal and interplanetary type II bursts. I. Basic properties}",
      journal = {\aap},
         year = 2001,
        month = oct,
       volume = {377},
        pages = {321-329},
          doi = {10.1051/0004-6361:20011067},
       adsurl = {https://ui.adsabs.harvard.edu/abs/2001A&A...377..321V}
}

@ARTICLE{2001ApJ...562L.103A,
       author = {{Asai}, A. and {Shimojo}, M. and {Isobe}, H. and {Morimoto}, T. and {Yokoyama}, T. and {Shibasaki}, K. and {Nakajima}, H.},
        title = "{Periodic Acceleration of Electrons in the 1998 November 10 Solar Flare}",
      journal = {\apjl},
         year = 2001,
        month = nov,
       volume = {562},
       number = {1},
        pages = {L103-L106},
          doi = {10.1086/338052},
archivePrefix = {arXiv},
       eprint = {astro-ph/0111018},
 primaryClass = {astro-ph},
       adsurl = {https://ui.adsabs.harvard.edu/abs/2001ApJ...562L.103A}
}

@ARTICLE{2002A&A...396..673V,
       author = {{Vr{\v{s}}nak}, B. and {Magdaleni{\'c}}, J. and {Aurass}, H. and {Mann}, G.},
        title = "{Band-splitting of coronal and interplanetary type II bursts. II. Coronal magnetic field and Alfv{\'e}n velocity}",
      journal = {\aap},
         year = 2002,
        month = dec,
       volume = {396},
        pages = {673-682},
          doi = {10.1051/0004-6361:20021413},
       adsurl = {https://ui.adsabs.harvard.edu/abs/2002A&A...396..673V}
}

@ARTICLE{2003A&A...400..329M,
       author = {{Mann}, G. and {Klassen}, A. and {Aurass}, H. and {Classen}, H.-T.},
        title = "{Formation and development of shock waves in the solar corona and the near-Sun interplanetary space}",
      journal = {\aap},
         year = 2003,
        month = mar,
       volume = {400},
        pages = {329-336},
          doi = {10.1051/0004-6361:20021593},
       adsurl = {https://ui.adsabs.harvard.edu/abs/2003A&A...400..329M}
}

@ARTICLE{2004A&A...413..753V,
       author = {{Vr{\v{s}}nak}, B. and {Magdaleni{\'c}}, J. and {Zlobec}, P.},
        title = "{Band-splitting of coronal and interplanetary type II bursts. III. Physical conditions in the upper corona and interplanetary space}",
      journal = {\aap},
         year = 2004,
        month = jan,
       volume = {413},
        pages = {753-763},
          doi = {10.1051/0004-6361:20034060},
       adsurl = {https://ui.adsabs.harvard.edu/abs/2004A&A...413..753V}
}

@ARTICLE{2004P&SS...52.1399G,
       author = {{Gopalswamy}, N.},
        title = "{Recent advances in the long-wavelength radio physics of the Sun}",
      journal = {\planss},
         year = 2004,
        month = dec,
       volume = {52},
       number = {15},
        pages = {1399-1413},
          doi = {10.1016/j.pss.2004.09.016},
       adsurl = {https://ui.adsabs.harvard.edu/abs/2004P&SS...52.1399G}
}

@ARTICLE{2005A&A...441..319M,
       author = {{Mann}, G. and {Klassen}, A.},
        title = "{Electron beams generated by shock waves in the solar corona}",
      journal = {\aap},
         year = 2005,
        month = oct,
       volume = {441},
       number = {1},
        pages = {319-326},
          doi = {10.1051/0004-6361:20034396},
       adsurl = {https://ui.adsabs.harvard.edu/abs/2005A&A...441..319M}
}

@ARTICLE{2007ApJ...665..799C,
       author = {{Cho}, K.-S. and {Lee}, J. and {Gary}, D.~E. and {Moon}, Y.-J. and {Park}, Y.~D.},
        title = "{Magnetic Field Strength in the Solar Corona from Type II Band Splitting}",
      journal = {\apj},
         year = 2007,
        month = aug,
       volume = {665},
       number = {1},
        pages = {799-804},
          doi = {10.1086/519160},
       adsurl = {https://ui.adsabs.harvard.edu/abs/2007ApJ...665..799C}
}

@ARTICLE{2013ApJ...775...38S,
       author = {{Sasikumar Raja}, K. and {Ramesh}, R.},
        title = "{Low-frequency Observations of Transient Quasi-periodic Radio Emission from the Solar Atmosphere}",
      journal = {\apj},
         year = 2013,
        month = sep,
       volume = {775},
       number = {1},
          eid = {38},
        pages = {38},
          doi = {10.1088/0004-637X/775/1/38},
archivePrefix = {arXiv},
       eprint = {1611.05227},
 primaryClass = {astro-ph.SR},
       adsurl = {https://ui.adsabs.harvard.edu/abs/2013ApJ...775...38S}
}

@ARTICLE{2022ApJ...940...80R,
       author = {{Ramesh}, R. and {Kathiravan}, C.},
        title = "{Polarization Observations of a Split-band Type II Radio Burst from the Solar Corona}",
      journal = {\apj},
         year = 2022,
        month = nov,
       volume = {940},
       number = {1},
          eid = {80},
        pages = {80},
          doi = {10.3847/1538-4357/ac9c65},
       adsurl = {https://ui.adsabs.harvard.edu/abs/2022ApJ...940...80R}
}

@INCOLLECTION{Aurass1997,
       author = {{Aurass}, Henry},
        title = "{Coronal Mass Ejections and Type II Radio Bursts}",
    booktitle = {Coronal Physics from Radio and Space Observations},
         year = 1997,
      series = {Lecture Notes in Physics},
       editor = {{Trottet}, Gerard},
       volume = {483},
    publisher = {Springer},
        pages = {135},
          doi = {10.1007/BFb0106455},
       adsurl = {https://ui.adsabs.harvard.edu/abs/1997LNP...483..135A}
}

@ARTICLE{Benz2009,
       author = {{Benz}, A.~O. and {Monstein}, C. and {Meyer}, H. and {Manoharan}, P.~K. and {Ramesh}, R. and {Altyntsev}, A. and {Lara}, A. and {Paez}, J. and {Cho}, K. -S.},
        title = "{A World-Wide Net of Solar Radio Spectrometers: e-CALLISTO}",
      journal = {Earth Moon Planets},
         year = 2009,
        month = apr,
       volume = {104},
       number = {1-4},
        pages = {277-285},
          doi = {10.1007/s11038-008-9267-6},
       adsurl = {https://ui.adsabs.harvard.edu/abs/2009EM&P..104..277B}
}

@INCOLLECTION{Gopalswamy2006,
  author    = {{Gopalswamy}, N.},
  title     = {{Coronal Mass Ejections and Type II Radio Bursts}},
  booktitle = {Solar Eruptions and Energetic Particles},
  editor    = {{Gopalswamy}, N. and {Mewaldt}, R. and {Torsti}, J.},
  series    = {Geophysical Monograph Series},
  volume    = {165},
  publisher = {American Geophysical Union},
  address   = {Washington, DC},
  year      = {2006},
  pages     = {207--220},
  doi       = {10.1029/9781118666203.ch18},
  adsurl    = {https://ui.adsabs.harvard.edu/abs/2006GMS...165..207G}
}

@ARTICLE{Hari2015,
       author = {{Hariharan}, K. and {Ramesh}, R. and {Kathiravan}, C.},
        title = "{Observations of Near-Simultaneous Split-Band Solar Type-II Radio Bursts at Low Frequencies}",
      journal = {\solphys},
         year = 2015,
        month = sep,
       volume = {290},
       number = {9},
        pages = {2479-2489},
          doi = {10.1007/s11207-015-0761-5},
       adsurl = {https://ui.adsabs.harvard.edu/abs/2015SoPh..290.2479H}
}

@ARTICLE{Jha2025,
       author = {{Jha}, Rishikesh G. and {Sasikumar Raja}, K. and {Ramesh}, R. and {Kathiravan}, C. and {Monstein}, Christian},
        title = "{Relative Strengths of Fundamental and Harmonic Emissions of Solar Radio Type II Bursts}",
      journal = {\solphys},
         year = 2025,
        month = nov,
       volume = {300},
       number = {12},
          eid = {168},
        pages = {168},
          doi = {10.1007/s11207-025-02589-8},
archivePrefix = {arXiv},
       eprint = {2511.15011},
 primaryClass = {astro-ph.SR},
       adsurl = {https://ui.adsabs.harvard.edu/abs/2025SoPh..300..168J}
}

@ARTICLE{KSR2022,
       author = {{Sasikumar Raja}, K. and {Venkata}, Suresh and {Singh}, Jagdev and {Raghavendra Prasad}, B.},
        title = "{Solar coronal magnetic fields and sensitivity requirements for spectropolarimetry channel of VELC onboard Aditya-L1}",
      journal = {Adv. Space Res.},
         year = 2022,
        month = jan,
       volume = {69},
       number = {1},
        pages = {814-822},
          doi = {10.1016/j.asr.2021.10.053},
archivePrefix = {arXiv},
       eprint = {2110.14179},
 primaryClass = {astro-ph.SR},
       adsurl = {https://ui.adsabs.harvard.edu/abs/2022AdSpR..69..814S}
}

@ARTICLE{Kishore2016,
       author = {{Kishore}, P. and {Ramesh}, R. and {Hariharan}, K. and {Kathiravan}, C. and {Gopalswamy}, N.},
        title = "{Constraining the Solar Coronal Magnetic Field Strength using Split-band Type II Radio Burst Observations}",
      journal = {\apj},
         year = 2016,
        month = nov,
       volume = {832},
       number = {1},
          eid = {59},
        pages = {59},
          doi = {10.3847/0004-637X/832/1/59},
       adsurl = {https://ui.adsabs.harvard.edu/abs/2016ApJ...832...59K}
}

@ARTICLE{Lin2004,
       author = {{Lin}, H. and {Kuhn}, J.~R. and {Coulter}, R.},
        title = "{Coronal Magnetic Field Measurements}",
      journal = {\apjl},
         year = 2004,
        month = oct,
       volume = {613},
       number = {2},
        pages = {L177-L180},
          doi = {10.1086/425217},
       adsurl = {https://ui.adsabs.harvard.edu/abs/2004ApJ...613L.177L}
}

@INCOLLECTION{Nelson1985srph.book..333N,
  author    = {{Nelson}, G.~J. and {Melrose}, D.~B.},
  title     = {{Type II bursts}},
  booktitle = {Solar Radiophysics: Studies of Emission from the Sun at Metre Wavelengths},
  editor    = {{McLean}, D.~J. and {Labrum}, N.~R.},
  publisher = {Cambridge University Press},
  year      = {1985},
  pages     = {333--359},
  adsurl    = {https://ui.adsabs.harvard.edu/abs/1985srph.book..333N}
}

@ARTICLE{Ramesh12,
   author = {{Ramesh}, R. and {Kathiravan}, C. and {Anna Lakshmi}, M. and {Gopalswamy}, N. and 
{Umapathy}, S.},
    title = "{The Location of Solar Metric Type II Radio Bursts with Respect to the Associated Coronal Mass Ejections}",
  journal = {\apj},
     year = {2012},
   volume = 752,
    pages = {107},
    doi = {10.1088/0004-637X/752/2/107},
   adsurl = {https://ui.adsabs.harvard.edu/abs/2012ApJ...752..107R/abstract}
}

@article{Kishore2014,
  author  = {Kishore, P. and Kathiravan, C. and Ramesh, R. and
             Rajalingam, M. and Barve, Indrajit V.},
  title   = {Gauribidanur Low-Frequency Solar Spectrograph},
  journal = {\solphys},
  year    = {2014},
  volume  = {289},
  pages   = {3995--4005},
  doi     = {10.1007/s11207-014-0539-1}
}

@INPROCEEDINGS{2011ASInC...2...55R,
       author = {{Ramesh}, R.},
        title = "{Low frequency solar radio astronomy at the Indian Institute of Astrophysics (IIA)}",
    booktitle = {Astronomical Society of India Conference Series},
         year = 2011,
       series = {Astronomical Society of India Conference Series},
       volume = {2},
        month = jan,
        pages = {55-61},
       adsurl = {https://ui.adsabs.harvard.edu/abs/2011ASInC...2...55R}
}

@ARTICLE{Ramesh2022,
   author = {{Ramesh}, R. and {Kathiravan}, C.},
    title = "{New Results from the Spectral Observations of Solar Coronal Type II Radio Bursts}",
  journal = {\apj},
     year = {2022},
    month = feb,
   volume = 926,
    pages = {38},
    doi = {10.3847/1538-4357/ac4bd6}, 
    adsurl = {https://ui.adsabs.harvard.edu/abs/2022ApJ...926...38R/abstract}
}

@ARTICLE{Vema2013,
       author = {{Vemareddy}, P. and {Ambastha}, A. and {Wiegelmann}, T.},
        title = "{Magnetic structure of solar active region NOAA 11158}",
      journal = {Bull. Astron. Soc. India},
         year = 2013,
        month = sep,
       volume = {41},
       number = {3},
        pages = {183},
          doi = {10.48550/arXiv.1310.6895},
archivePrefix = {arXiv},
       eprint = {1310.6895},
 primaryClass = {astro-ph.SR},
       adsurl = {https://ui.adsabs.harvard.edu/abs/2013BASI...41..183V}
}

@ARTICLE{Vema2022,
       author = {{Vemareddy}, P. and {D{\'e}moulin}, P. and {Sasikumar Raja}, K. and {Zhang}, J. and {Gopalswamy}, N. and {Vasantharaju}, N.},
        title = "{Eruption of the EUV Hot Channel from the Solar Limb and Associated Moving Type IV Radio Burst}",
      journal = {\apj},
         year = 2022,
        month = mar,
       volume = {927},
       number = {1},
          eid = {108},
        pages = {108},
          doi = {10.3847/1538-4357/ac4dfe},
archivePrefix = {arXiv},
       eprint = {2201.06899},
 primaryClass = {astro-ph.SR},
       adsurl = {https://ui.adsabs.harvard.edu/abs/2022ApJ...927..108V}
}

@ARTICLE{Wild1950,
       author = {{Wild}, J.~P.},
        title = "{Observations of the Spectrum of High-Intensity Solar Radiation at Metre Wavelengths. III. Isolated Bursts}",
      journal = {Aust. J. Sci. Res. A},
         year = 1950,
        month = dec,
       volume = {3},
        pages = {541-557},
          doi = {10.1071/CH9500541},
       adsurl = {https://ui.adsabs.harvard.edu/abs/1950AuSRA...3..541W}
}

@ARTICLE{2009SoPh..259..227G,
  author  = {{Gopalswamy}, N. and {Thompson}, W. T. and {Davila}, J. M. and {Kaiser}, M. L. and {Yashiro}, S. and {M{\"a}kel{\"a}}, P. and {Michalek}, G. and {Bougeret}, J.-L. and {Howard}, R. A.},
  title   = {Relation Between Type II Bursts and CMEs Inferred from STEREO Observations},
  journal = {\solphys},
  year    = {2009},
  volume  = {259},
  pages   = {227--254},
  doi     = {10.1007/s11207-009-9382-1}
}

@ARTICLE{Gop2012,
       author = {{Gopalswamy}, Nat and {Nitta}, Nariaki and {Akiyama}, Sachiko and {M{\"a}kel{\"a}}, Pertti and {Yashiro}, Seiji},
        title = "{Coronal Magnetic Field Measurement from EUV Images Made by the Solar Dynamics Observatory}",
      journal = {\apj},
         year = 2012,
        month = jan,
       volume = {744},
       number = {1},
          eid = {72},
        pages = {72},
          doi = {10.1088/0004-637X/744/1/72},
archivePrefix = {arXiv},
       eprint = {1109.2925},
 primaryClass = {astro-ph.SR},
       adsurl = {https://ui.adsabs.harvard.edu/abs/2012ApJ...744...72G}
}

@ARTICLE{Alissandrakis2021,
  author  = {{Alissandrakis}, C. E. and {Nindos}, A. and {Patsourakos}, S. and {Hillaris}, A.},
  title   = {Multi-wavelength Observations of a Metric Type-II Event},
  journal = {\aap},
  year    = {2021},
  volume  = {654},
  eid     = {A112},
  pages   = {A112},
  doi     = {10.1051/0004-6361/202141672}
}

@ARTICLE{Alvarez1973,
  author  = {{Alvarez}, H. and {Haddock}, F. T.},
  title   = {Solar Wind Density Model from km-Wave Type III Bursts},
  journal = {\solphys},
  year    = {1973},
  volume  = {29},
  pages   = {197--209},
  doi     = {10.1007/BF00153449}
}

@ARTICLE{Aschwanden1994,
  author  = {{Aschwanden}, M. J. and {Benz}, A. O. and {Montello}, M. L.},
  title   = {Coherent-Phase or Random-Phase Acceleration of Electron Beams in Solar Flares},
  journal = {\apj},
  year    = {1994},
  volume  = {431},
  pages   = {432--449},
  doi     = {10.1086/174497}
}

@ARTICLE{Brueckner1995,
  author  = {{Brueckner}, G. E. and {Howard}, R. A. and {Koomen}, M. J. and {Korendyke}, C. M. and {Michels}, D. J. and {Moses}, J. D. and {Socker}, D. G. and {Dere}, K. P. and {Lamy}, P. L. and {Llebaria}, A. and {Bout}, M. V. and {Schwenn}, R. and {Simnett}, G. M. and {Bedford}, D. K. and {Eyles}, C. J.},
  title   = {The Large Angle Spectroscopic Coronagraph ({LASCO})},
  journal = {\solphys},
  year    = {1995},
  volume  = {162},
  pages   = {357--402},
  doi     = {10.1007/BF00733434}
}

@ARTICLE{Hari2014,
  author  = {{Hariharan}, K. and {Ramesh}, R. and {Kishore}, P. and {Kathiravan}, C. and {Gopalswamy}, N.},
  title   = {An Estimate of the Coronal Magnetic Field near a Solar Coronal Mass Ejection from Low-Frequency Radio Observations},
  journal = {\apj},
  year    = {2014},
  volume  = {795},
  eid     = {14},
  pages   = {14},
  doi     = {10.1088/0004-637X/795/1/14}
}

@ARTICLE{Jebaraj2021,
  author  = {{Jebaraj}, I. C. and {Kouloumvakos}, A. and {Magdaleni{\'c}}, J. and {Rouillard}, A. P. and {Mann}, G. and {Krupar}, V. and {Poedts}, S.},
  title   = {Generation of Interplanetary Type II Radio Emission},
  journal = {\aap},
  year    = {2021},
  volume  = {654},
  eid     = {A64},
  pages   = {A64},
  doi     = {10.1051/0004-6361/202141695}
}

@ARTICLE{Kouloumvakos2021,
  author  = {{Kouloumvakos}, A. and {Rouillard}, A. P. and {Warmuth}, A. and {Magdaleni{\'c}}, J. and {Jebaraj}, I. C. and {Mann}, G. and {Vainio}, R. and {Monstein}, C.},
  title   = {Coronal Conditions for the Occurrence of Type II Radio Bursts},
  journal = {\apj},
  year    = {2021},
  volume  = {913},
  eid     = {99},
  pages   = {99},
  doi     = {10.3847/1538-4357/abf435}
}

@ARTICLE{Kupriyanova2016,
  author  = {{Kupriyanova}, E. G. and {Kashapova}, L. K. and {Reid}, H. A. S. and {Myagkova}, I. N.},
  title   = {Relationship of Type III Radio Bursts with Quasi-Periodic Pulsations in a Solar Flare},
  journal = {\solphys},
  year    = {2016},
  volume  = {291},
  pages   = {3427--3438},
  doi     = {10.1007/s11207-016-0958-2}
}

@ARTICLE{Mancuso2013,
  author  = {{Mancuso}, S. and {Garzelli}, M. V.},
  title   = {Coronal Magnetic Field Strength from Type II Radio Emission: Complementarity with Faraday Rotation Measurements},
  journal = {\aap},
  year    = {2013},
  volume  = {560},
  eid     = {L1},
  pages   = {L1},
  doi     = {10.1051/0004-6361/201322645}
}

@ARTICLE{Mangeney1989,
  author  = {{Mangeney}, A. and {Pick}, M.},
  title   = {Quasi-Periodicities in Solar Type III Burst Groups},
  journal = {\aap},
  year    = {1989},
  volume  = {224},
  pages   = {242--244}
}

@ARTICLE{Monstein2007,
  author  = {{Monstein}, C. and {Ramesh}, R. and {Kathiravan}, C.},
  title   = {Radio Spectrum Measurements at the Gauribidanur Observatory},
  journal = {Bull. Astron. Soc. India},
  year    = {2007},
  volume  = {35},
  pages   = {473--480}
}

@ARTICLE{Normo2025,
  author  = {{Normo}, S. and {Morosan}, D. E. and {Zhang}, P. and {Zucca}, P. and {Vainio}, R.},
  title   = {Imaging and Spectropolarimetric Observations of a Band-Split Type II Solar Radio Burst with {LOFAR}},
  journal = {\aap},
  year    = {2025},
  volume  = {698},
  eid     = {A175},
  pages   = {A175},
  doi     = {10.1051/0004-6361/202553702}
}

@ARTICLE{Ramesh2003,
  author  = {{Ramesh}, R. and {Kathiravan}, C. and {Satya Narayanan}, A. and {Ebenezer}, E.},
  title   = {Metric Observations of Transient, Quasi-Periodic Radio Emission from the Solar Corona in Association with a ``Halo'' {CME} and an ``{EIT} Wave'' Event},
  journal = {\aap},
  year    = {2003},
  volume  = {400},
  pages   = {753--758},
  doi     = {10.1051/0004-6361:20030019}
}

@ARTICLE{Ramesh2005,
  author  = {{Ramesh}, R. and {Satya Narayanan}, A. and {Kathiravan}, C. and {Sastry}, Ch. V. and {Udaya Shankar}, N.},
  title   = {An Estimation of the Plasma Parameters in the Solar Corona Using Quasi-Periodic Metric Type III Radio Burst Emission},
  journal = {\aap},
  year    = {2005},
  volume  = {431},
  pages   = {353--357},
  doi     = {10.1051/0004-6361:20041130}
}

@ARTICLE{Ramesh2020,
  author  = {{Mahender}, Aroori and {Sasikumar Raja}, K. and {Ramesh}, R. and {Panditi}, Vemareddy and {Monstein}, Christian and {Ganji}, Yellaiah},
  title   = {A Statistical Study of Low-Frequency Solar Radio Type III Bursts},
  journal = {\solphys},
  year    = {2020},
  volume  = {295},
  number  = {11},
  eid     = {153},
  pages   = {153},
  doi     = {10.1007/s11207-020-01722-z}
}

@ARTICLE{Raoult1990,
  author  = {{Raoult}, A. and {Mangeney}, A. and {Vlahos}, L.},
  title   = {An Injection Model for Type III/V Bursts in Solar Flares},
  journal = {\aap},
  year    = {1990},
  volume  = {233},
  pages   = {229--234}
}

@ARTICLE{Roelof1989,
  author  = {{Roelof}, E. C. and {Pick}, M.},
  title   = {Type III Radio Bursts in a Fibrous Corona},
  journal = {\aap},
  year    = {1989},
  volume  = {210},
  pages   = {417--424}
}

@ARTICLE{Zimovets2012,
  author  = {{Zimovets}, I. V. and {Vilmer}, N. and {Chian}, A. C.-L. and {Sharykin}, I. N. and {Struminsky}, A. B.},
  title   = {Spatially Resolved Observations of a Split-Band Coronal Type II Radio Burst},
  journal = {\aap},
  year    = {2012},
  volume  = {547},
  eid     = {A6},
  pages   = {A6},
  doi     = {10.1051/0004-6361/201219454}
}

@ARTICLE{Shevchuk2024,
       author = {{Shevchuk}, M. and {Melnik}, V. and {Brazhenko}, A. and
                 {Dorovskyy}, V. and {Frantsuzenko}, A. and {Poedts}, S. and
                 {Magdaleni{\'c}}, J.},
        title = "{Polarization properties of the decameter spikes}",
      journal = {Front. Astron. Space Sci.},
         year = {2024},
       volume = {11},
        pages = {1396326},
          doi = {10.3389/fspas.2024.1396326},
          url = {https://doi.org/10.3389/fspas.2024.1396326}
}

@article{Melnik2021,
  author  = {Melnik, V. N. and Konovalenko, A. A. and Dorovskyy, V. V. and Lecacheux, A. and Rucker, H. O. and others},
  title   = {Exploration of the Solar Decameter Radio Emission with the UTR-2 Radio Telescope},
  journal = {Radio Phys. Radio Astron.},
  year    = {2021},
  volume  = {26},
  number  = {1},
  pages   = {74--89},
  doi     = {10.15407/rpra26.01.074}
}

@ARTICLE{Gopalswamy2012,
    author = {{Gopalswamy}, N. and {M{\"a}kel{\"a}}, P. and {Yashiro}, S. and {Davila}, J.~M.},
    title = "{The Relationship Between the Expansion Speed and Radial Speed of CMEs Confirmed Using Quadrature Observations of the 2011 February 15 CME}",
    journal = {Sun Geosph.},
    year = {2012},
    volume = {7},
    number = {1},
    pages = {7--11},
    archivePrefix = {arXiv},
    eprint = {1205.0744},
    primaryClass = {astro-ph.SR},
    adsurl = {https://ui.adsabs.harvard.edu/abs/2012SunGe...7....7G},
    url = {https://sungeosphere.org/00SGArhiv/SG\_v7\_No1\_2012-pp-7-11.pdf}
}
%
%
%
%

\end{document}